%% file: main.tex
\documentclass[10pt,journal]{IEEEtran}
\usepackage[T1]{fontenc}
\usepackage{amsmath,amssymb}
\usepackage{booktabs,array}
\newcolumntype{L}[1]{>{\raggedright\arraybackslash}p{#1}}
\usepackage{graphicx}
\usepackage{float}
\graphicspath{{figures/}}
\usepackage{tikz}
\usetikzlibrary{arrows.meta,positioning}
\usepackage{xcolor}
\usepackage{url}
\usepackage{cite}
\usepackage{placeins}
\usepackage{balance}
\usepackage[hidelinks]{hyperref}

\title{PMA: Tool-Augmented Programmatic Music\\Production with a General-Purpose LLM Agent}
\author{WU Ziyang\\Independent Researcher}

\begin{document}
\maketitle

\begin{abstract}
Can a general-purpose large language model (LLM) agent, without music-specific fine-tuning or rendered-audio feedback, turn a short text brief into a mixed instrumental track and an editable music project? We present the Programmatic Music Agent (PMA), which couples an off-the-shelf LLM with 24 music-production tools exposed through the Model Context Protocol, an editable symbolic project representation, and a deterministic renderer. The agent composes, arranges, selects and designs sounds, applies effects, configures routing and automation, and mixes. To our knowledge, PMA is the first general-purpose LLM agent to autonomously complete the full instrumental production chain and deliver both a mixed stereo track and a fully editable project. We compare PMA with three text-to-music systems and one text-to-MIDI baseline on 20 briefs spanning five styles. PMA ranks second by mean score on its four core metrics: SongEval Musicality, AudioBox Content Enjoyment, AudioBox Production Quality, and CLAP similarity. It significantly outperforms ACE-Step 1.5 XL with a 4B language model on Musicality (3.00 vs. 2.71) and Production Quality (8.00 vs. 7.79). Against the strongest baseline, ACE Music V1, we detect no significant difference in Production Quality or CLAP similarity, but PMA scores lower on Musicality and Content Enjoyment. PMA also passes the most heuristic structural checks (14 of 23). These results suggest that tool-augmented general-purpose agents are a viable, inspectable route to instrumental music production.
\end{abstract}

\input{sections/01_introduction}

\begin{table*}[t]
\caption{Comparison of the closest systems along input, agent/model, production scope, output, and evaluation dimensions. ``Full mix'' indicates whether a complete mixed stereo track is a primary output; ``Same-brief T2M eval'' indicates a controlled comparison against strong text-to-music baselines on identical briefs.}
\label{tab:related}
\centering
\footnotesize
\setlength{\tabcolsep}{3.5pt}
\renewcommand{\arraystretch}{1.12}
\begin{tabular}{@{}L{0.125\linewidth}L{0.135\linewidth}L{0.135\linewidth}L{0.215\linewidth}L{0.125\linewidth}L{0.075\linewidth}L{0.095\linewidth}@{}}
\toprule
Work & Input & Agent/model & Production scope & Output & Full mix & Same-brief T2M eval \\
\midrule
\textbf{PMA (ours)} & Text brief & Single general-purpose LLM & Composition, arrangement, instruments/synth, effects, routing, automation, mixing & Finished mix + editable project & Yes & Yes \\
IteraSong \cite{iterasong} & Labeled pop draft + instructions & LLM + MCP editing tools & Symbolic multi-track editing & Editable symbolic project & No & No \\
FilmComposer \cite{filmcomposer} & Silent-film clips & Multi-agent + MusicGen + visual module & Generation, assessment, arrangement, mix & Film score audio & Partial & No \\
Libretto \cite{libretto} & Symbolic grammar & LLM agent & Symbolic generation and revision & Symbolic music & No & No \\
Incremental symbolic editing \cite{incremental} & ABC score + instructions & LoRA-adapted LLM & Symbolic editing (chord add, inpaint, transpose) & Symbolic score & No & No \\
RIME \cite{rime} & Existing track + edit instructions & Multimodal LLM agent & Post-production editing & Edited audio & Post only & No \\
LLM2Fx-Tools \cite{llm2fx} & Audio + query & LLM tool calling & Audio effect chain & Processed audio & No & No \\
MusicAgent \cite{musicagent} & User request & LLM tool orchestration & Invokes external music models/APIs & Tool outputs & No & No \\
ARRANGE \cite{arrange} & Existing piano + vocal references & LLM agent skills & Vocal layering & Vocal arrangement & No & No \\
MIDI-LLM \cite{midillm} / ComposerX \cite{composerx} & Text / symbolic & Symbolic LLM / multi-agent & Symbolic generation & MIDI / symbolic & No & No \\
\bottomrule
\end{tabular}
\end{table*}

\begin{figure*}[t]
\centering
\includegraphics[width=\textwidth]{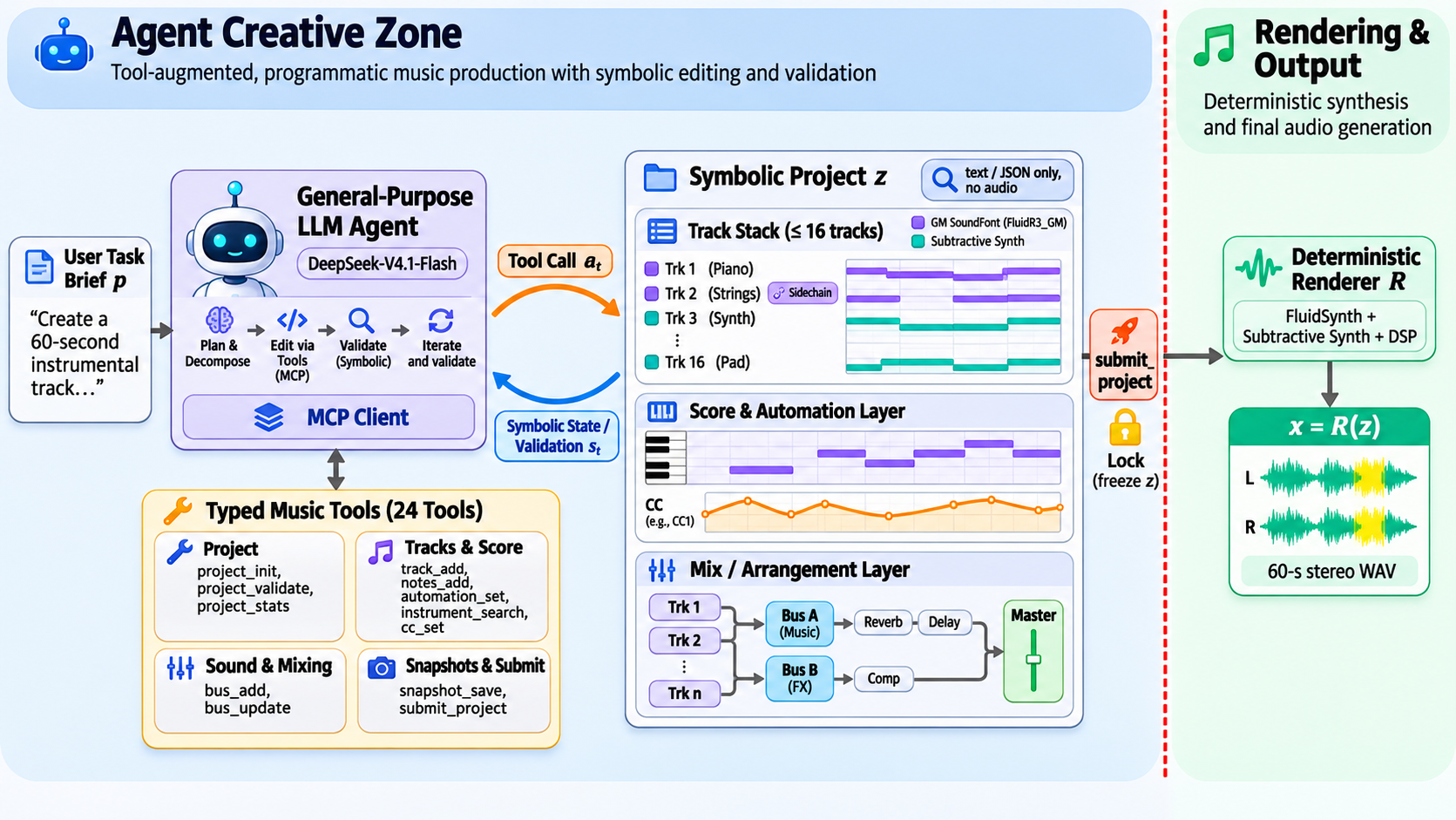}
\caption{Overview of PMA's tool-augmented programmatic music production workflow. The agent edits a symbolic music project through typed music tools and observes only symbolic states. After submission, an external deterministic renderer produces the audio, which is never fed back to the agent in this study.}
\label{fig:pipeline}
\end{figure*}

\begin{table*}[t]
\caption{Music tools exposed in the production environment (24 in total).}
\label{tab:tools}
\centering
\small
\renewcommand{\arraystretch}{1.12}
\begin{tabular}{@{}L{0.155\linewidth}L{0.455\linewidth}L{0.34\linewidth}@{}}
\toprule
Category & Tools & Function \\
\midrule
Project & \texttt{project\_init}, \texttt{project\_get}, \texttt{project\_set}, \texttt{project\_validate}, \texttt{project\_stats} & Create, read, and modify the project; schema validation; symbolic statistics \\
Tracks & \texttt{track\_add}, \texttt{track\_update}, \texttt{track\_remove}, \texttt{track\_list}, \texttt{instrument\_search} & Manage up to 16 tracks; search FluidR3\_GM instruments and drum kits \\
Score and control & \texttt{notes\_add}, \texttt{notes\_update}, \texttt{notes\_delete}, \texttt{notes\_list}, \texttt{cc\_set}, \texttt{cc\_add}, \texttt{automation\_set} & Edit notes, MIDI CC events, and parameter automation curves \\
Mixing & \texttt{bus\_add}, \texttt{bus\_update}, \texttt{bus\_remove} & Create and configure mix buses and routing \\
Snapshots \& submit & \texttt{snapshot\_save}, \texttt{snapshot\_list}, \texttt{snapshot\_restore}, \texttt{submit\_project} & Save, inspect, and restore project states; lock and submit the final project \\
\bottomrule
\end{tabular}
\end{table*}

\input{sections/02_related_work}
\input{sections/03_method}
\input{sections/04_experimental_setup}
\input{sections/05_results}

\input{sections/06_conclusion}

\input{sections/07_references}
\balance
\end{document}

%% file: sections/01_introduction.tex
\section{Introduction}

Can a general-purpose large language model (LLM) agent, given only a short textual brief and without music-specific fine-tuning, autonomously perform the complete production chain of an instrumental piece, including composition and arrangement, instrument or synthesizer selection, effects, routing, automation, and mixing, and deliver both a listenable stereo mix and a fully editable music project? We answer this question affirmatively. Our working hypothesis is that general-purpose LLM agents already possess sufficient musical knowledge to compose and arrange a piece of music, and that their main limitation is the lack of production tools that expose an editable symbolic project and callable editing operations. Under this hypothesis, once music production is decomposed into an editable symbolic project and callable production tools, a general-purpose agent can complete the full workflow from composition to mix.

Existing LLM-based music systems cover only parts of this chain. Symbolic music generation and editing systems such as MIDI-LLM \cite{midillm}, Libretto \cite{libretto}, and an incremental symbolic-editing model built on an adapted general-purpose instruction LLM \cite{incremental} operate on note-level or grammar-level representations and do not address instrument timbre, effects chains, buses, or mixing. The interactive DAW agent IteraSong \cite{iterasong} lets users edit a multi-track project via natural-language instructions, but starts from an existing labeled pop draft and focuses on symbolic editing primitives rather than autonomously producing a finished mixed track from a text brief. FilmComposer \cite{filmcomposer} combines a visual module, rhythm-controllable MusicGen, and multi-agent assessment, arrangement, and mixing for silent-film scoring; it is a multi-model, multi-agent, video-conditioned pipeline rather than a single general-purpose LLM operating a unified editable project. RIME \cite{rime} and LLM2Fx-Tools \cite{llm2fx} target post-production and effect-chain tool calling on existing audio, while MusicAgent \cite{musicagent} orchestrates external music models and APIs without a unified timbre, effects, routing, and mixing project as its deliverable. To our knowledge, no prior work brings together a single general-purpose LLM agent that acts autonomously on text-brief-only input, full coverage of the production chain from composition and arrangement through sound design, effects, routing, and mixing, and the dual output of a listenable final mix and a fully editable project.

To fill this gap, we design and implement two mutually supporting components. The first is an LLM-oriented music-production tool suite and programmatic workstation, exposed through the Model Context Protocol (MCP), together with an editable symbolic project representation and a deterministic renderer. The second is a general-purpose LLM agent used off the shelf, without music-specific fine-tuning or task-specific training, which operates this workstation with no rendered-audio feedback. We refer to this complete system as the Programmatic Music Agent (PMA).

The agent may reason over multiple steps, call tools repeatedly, inspect symbolic states, and restore snapshots, but before submitting the project it receives no rendered audio or waveform-derived feedback. The environment provides no templates, reference audio, automatic orchestration, or hidden scoring rubric. We compare PMA with strong text-to-music baselines as well as a symbolic MIDI-only baseline under identical prompts and a unified evaluation protocol covering perceptual quality, semantic alignment, structural constraints, and signal-level diagnostics, with paired prompt-level bootstrap confidence intervals.

PMA ranks second among the five systems on each of the four core metrics, behind only ACE Music V1. It is significantly higher than ACE-Step 1.5 Base on all five SongEval dimensions and on AudioBox CU and PQ, and significantly higher than ACE-Step 1.5 XL + 4B LM on musicality, clarity, naturalness, CU, and PQ. Against ACE Music V1, PMA shows no significant difference on PQ, clarity, and CLAP, while scoring lower on musicality, CE, coherence, memorability, naturalness, CU, and PC. Structural-check and signal diagnostics support this picture: PMA satisfies more automatic brief constraints than any baseline and has flatter dynamics than the two ACE-Step variants; its stereo field is narrower and its production complexity is lower than those of the ACE systems.

In summary, these results show that an off-the-shelf LLM agent equipped with editable symbolic tools can already deliver a competitive mix and a higher structural-check pass rate than the baselines, without music-specific training or auditory feedback.

Our contributions are as follows.
\begin{enumerate}
\item \textbf{The first general-purpose LLM agent to autonomously complete the full instrumental production chain and deliver both a finished mix and an editable project, to our knowledge.} Without music-specific fine-tuning, preset templates, or rendered-audio feedback, the agent uses music tools to compose, arrange, and mix, returning both a listenable stereo mix and a fully editable symbolic project.
\item \textbf{Our LLM-oriented music-production tool suite and programmatic workstation.} It comprises 24 MCP music tools, an editable symbolic project model, and a deterministic renderer designed for LLM operation.
\item \textbf{A controlled same-brief comparison with strong text-to-music baselines.} On 20 fixed briefs, PMA is compared with strong text-to-music baselines under identical prompts and a unified evaluation protocol, showing that the programmatic route is broadly comparable to strong text-to-music systems.
\end{enumerate}

The rest of the paper is organized as follows. Section~II reviews related work, Section~III describes the method, Section~IV presents the experimental setup, Section~V reports results, and Section~VI concludes with future directions.

%% file: sections/02_related_work.tex
\section{Related Work}

\subsection{Text-to-Music Generation}

Neural audio generation has progressed from autoregressive waveform models such as SampleRNN \cite{samplernn} to text-conditioned music systems. MusicLM models audio as a hierarchy of discrete tokens and generates music from free-form text \cite{musiclm}; MusicGen uses a single-stage language model over compressed audio tokens with text and melody conditioning \cite{musicgen}; AudioLDM applies latent diffusion to text-to-audio generation \cite{audioldm}. Recent systems such as ACE-Step 1.5 \cite{ace} and ACE Music V1 \cite{acemusic} further raise the quality of open and general music generation; in our experiments, ACE-Step 1.5 Base, ACE-Step 1.5 XL + 4B LM, and ACE Music V1 serve as strong baselines spanning a wide range of generation quality. These models produce rich timbres and high overall musicality, and the strongest ones define the quality frontier in our comparison. However, their output is a waveform: note-level structure, instrumentation, effects, routing, and mix parameters remain implicit and difficult to inspect or edit. Our work studies the complementary regime in which the production state itself is explicit, editable, and auditable.

\subsection{Symbolic Music Generation and LLM-Based Composition/Editing}

Symbolic music generation represents music as discrete events rather than waveforms. Early symbolic modeling spans hierarchical latent-variable models \cite{musicvae}, expressive piano generation with the MAESTRO dataset \cite{maestro}, beat-based symbolic generation \cite{poptransformer}, diffusion models for symbolic music \cite{symbolic_diffusion}, large-scale symbolic pre-training \cite{musicbert}, and multitrack transcription \cite{mt3}. Music Transformer models long-term structure over symbolic sequences \cite{musictransformer}, and subsequent work has explored text-to-symbolic generation and LLM-based music understanding with symbolic representations, including MuseCoco \cite{musecoco}, ChatMusician \cite{chatmusician}, and MIDI-LLM \cite{midillm}, which adapts a language model to a text-to-MIDI token vocabulary. Multi-step symbolic composition has also been studied with LLM agents, such as ComposerX \cite{composerx} and ByteComposer \cite{bytecomposer}. More recent work makes the symbolic artifact persistent and editable for LLM agents: Libretto defines an LLM-native grammar with explicit onset slots, voices, and bar-level organization, and evaluates and revises pieces along rhythm, harmony, melody, texture, form, and variation \cite{libretto}; Fernandes \emph{et al.} adapt a general-purpose instruction LLM with LoRA for persistent ABC editing through chord addition, inpainting, and transposition \cite{incremental}; and IteraSong exposes a hierarchical action space of symbolic editing primitives through MCP tools in a web DAW, starting from a fully labeled pop draft and supporting an interactive generate--audition--edit--refine loop \cite{iterasong}. These systems establish that musical structure can be made inspectable and editable for LLM agents. Their action space, however, remains symbolic: they do not select or design instrument timbres, configure effects and buses, or produce a mixed stereo track. Our work extends the object of agent control from a symbolic score to a full production project and its rendered audio.

\subsection{LLM Agents for Music Production and Post-Production}

Modern LLM agents build on transformer architectures \cite{vaswani} and large-scale pretraining \cite{brown}, and use tools through interleaved reasoning and acting \cite{react,toolformer}. General agent frameworks further explore self-reflection \cite{reflexion}, structured search over reasoning steps \cite{tot}, and multi-agent role decomposition \cite{metagpt}. In music, MusicAgent orchestrates external music models and APIs, decomposing a user request into sub-tasks and invoking suitable tools \cite{musicagent}; TuneGenie reasons about listener preferences to construct prompts for a hosted generator \cite{tunegenie}. Both operate at the level of model or prompt orchestration rather than a unified editable production state. A second line of work targets existing audio. LLM2Fx-Tools learns to call audio-effect modules and infer effect chains and parameters \cite{llm2fx}; RIME builds large-scale instruction--edit data and evaluates multimodal LLM agents for music post-production with stem separation, mixing, and studio effects \cite{rime}; and ARRANGE organizes agentic skills for layering vocals onto an existing piano recording, with deterministic validation and editable intermediate artifacts \cite{arrange}. These systems edit or post-process existing recordings rather than autonomously producing a complete arrangement and mix from a text brief. FilmComposer is closest to full production: it combines a visual module, rhythm-controllable MusicGen, and multi-agent assessment, arrangement, and mixing for silent-film clips \cite{filmcomposer}. It is, however, a multi-model, multi-agent, video-conditioned pipeline rather than a single general-purpose LLM operating one unified editable project, and it is not compared with strong text-to-music models on identical briefs under a shared scoring protocol.

In contrast, our setting is minimal on the input side and broad on the action side: a single off-the-shelf general-purpose LLM receives one text brief, with no music-specific fine-tuning, no template, and no rendered-audio feedback; through 24 MCP tools it controls the full production chain, including notes, MIDI CC, instruments and synthesizers, effects, buses, automation, and mixing, and delivers both a stereo mix and its fully editable project. Table~\ref{tab:related} summarizes the closest systems along these dimensions.

\paragraph{Summary}
Prior work has advanced text-to-music generation, symbolic music editing, and LLM agents for specific music tasks. Table~\ref{tab:related} summarizes the closest systems; to our knowledge, none combines a single general-purpose LLM agent, text-brief-only input, full composition-to-mix tool coverage, and the dual output of a mixed track and an editable project.

%% file: sections/03_method.tex
\section{Method: Tool-Augmented Programmatic Music Production}

We study whether a general-purpose LLM agent can produce instrumental music by editing an explicit, machine-readable music project instead of generating a waveform end to end. PMA is instantiated with an off-the-shelf LLM without music-specific fine-tuning, task-specific training, or parameter updates. It operates a restricted music workstation through structured tool calls, and a deterministic renderer converts the final submitted project into stereo audio. We call the approach \emph{programmatic} because the musical content is specified by symbolic objects, including notes, control events, instrument and synthesizer settings, effects, routing, and automation, that are produced by the agent through tool calls and can be inspected and reproduced independently of the language model. The agent does not need to emit executable code; all interactions occur through typed tool calls.

\subsection{Task Formulation and Workflow}

Given an English brief $p$ requesting an instrumental track, the system outputs a stereo audio waveform $x$. The workflow separates composition from realization. The LLM agent constructs and edits a symbolic project $z$; a deterministic renderer $R$ then produces $x=R(z)$. This contract makes every musical decision an explicit part of the project rather than an implicit output of an audio generator. The project records what is played, by which instrument or synthesizer, with which effects, and at which level.

PMA receives one user request and must deliver a complete project within that task. This does not mean a single model call or a single generation: the agent may reason for many steps, issue many tool calls, inspect symbolic project states, validate edits, and save or restore snapshots before submitting. The defining restriction is informational: before submission, no rendered audio, spectrogram, loudness measurement, or other waveform-derived signal is returned to the agent. Fig.~\ref{fig:pipeline} summarizes the workflow. Submission ends the agent's editing session; rendering happens afterward, outside the agent's tool set.

\subsection{Agent and Tool Interface}

PMA is hosted by the official DeepSeek Harness (DSH) client \cite{deepseekharness} and communicates with the music environment over the Model Context Protocol (MCP). The client provides planning and tool invocation, and the agent's action space is restricted to music tools. Within a task, the agent sees only the task prompt and textual tool responses. In the studied configuration, 24 music tools are exposed; they are grouped in Table~\ref{tab:tools}. The tool surface is intentionally general: it describes a music workstation, not a composition recipe. The environment provides no templates, progression generators, arrangement heuristics, style rules, reference audio, or hidden scoring rubric.

Edits are atomic and validated. If a call contains an invalid parameter, reference, or timing value, the tool returns an explanatory error and leaves the project unchanged. Batch operations are supported for notes, allowing the agent to write or modify phrases in a single call; assigned note identifiers enable later update and deletion. Project validation and statistics inspect the symbolic object only and never render audio. Snapshots allow the agent to branch or roll back before submission.

The agent receives a short instruction followed by the brief verbatim: create an instrumental piece, choose its own production method, and submit the project when finished. No example arrangement, workflow, instrumentation, or evaluation criterion is provided. Model and inference parameters are reported in Section~IV.

\subsection{Project Representation}

A project specifies the complete score and signal path for one piece. Musical positions are expressed in beats (quarter notes) and converted to seconds through a tempo map that supports tempo changes; the output duration is fixed at the task's setting. A project contains at most 16 tracks, each of one of two kinds.

\emph{Instrument tracks} use FluidSynth \cite{fluidsynth} with the FluidR3\_GM SoundFont \cite{fluidr3gm}, covering General MIDI melodic instruments and drum kits. PMA selects instruments by name or program number through \texttt{instrument\_search}. \emph{Synthesizer tracks} use a built-in deterministic subtractive synthesizer with configurable oscillators (sine, saw, square, triangle, noise), detuning, oscillator levels, noise mix, ADSR envelope, amplitude and pitch LFOs, and a track filter.

Each note specifies pitch, start beat, duration, velocity, and an optional micro-timing offset. Instrument tracks additionally accept MIDI CC events (e.g., modulation, expression, sustain, brightness, volume, and pan). For any track, the agent can set automation curves for gain, pan, and filter cutoff, or for bus gain. Automation points are given as \texttt{\{beat, value\}} pairs and interpolated piecewise linearly.

Each track has a fixed signal chain: static or automated filter; an ordered effects list drawn from deterministic convolution reverb, delay, chorus, compressor, and distortion; optional sidechain ducking driven by a chosen source track; gain and pan automation plus a track fader; and routing to the master bus or to a named mix bus. A bus can carry its own ordered effects, gain, and gain automation. The master stage applies gain and a final limiter. The project also stores named snapshots for symbolic rollback and branching.

\subsection{Deterministic Rendering Pipeline}

The renderer contains no learned audio model. Instrument tracks are synthesized with FluidSynth \cite{fluidsynth} and the FluidR3\_GM SoundFont \cite{fluidr3gm}; synthesizer tracks are rendered by the built-in subtractive synthesizer. Each track is then processed in the order described above, summed through its assigned bus, and passed through the master stage. All filters, time-based effects, dynamics processing, sidechain curves, and automations are deterministic implementations.

The output is a 48~kHz, stereo, 32-bit floating-point WAV file. Rendering is deterministic: identical project content produces identical PCM samples, and the submitted project alone determines the resulting waveform.

\subsection{Design Rationale and Scope}

The design makes two trade-offs. First, it separates musical decision-making from sound realization: the agent explicitly controls notes, orchestration, synthesis parameters, effects, and the mix, but timbre and performance nuance are bounded by the SoundFont and the deterministic synthesizer. Second, it offers a richer action space than MIDI-only generation: the agent can choose instruments or design synth timbres, route buses, automate filters and levels, and apply effects, so a symbolic composition can be realized directly as a mixed stereo track.

The method is therefore not a new learned text-to-music generator. It is a controlled testbed for asking how far the agent can go when given an explicit, editable music workstation. The next section specifies the prompts, baseline systems, evaluation metrics, and statistical protocol used to answer that question.

%% file: sections/04_experimental_setup.tex
\section{Experimental Setup}

\subsection{Briefs and Task Design}

We evaluate on a fixed set of 20 English briefs balanced across five styles---ambient, techno, house, synthwave, and cinematic. Each style contributes four briefs: two open descriptions and two structured briefs. Ten briefs are open, specifying a style, scene, and mood without hard constraints. The other ten are structured, adding requirements that are verifiable from the audio, such as tempo, key, timed entrances, energy changes, or rhythmic-pattern changes. Across the ten structured briefs, the hidden rubric contains 23 automatic checks: seven briefs have two checks, three briefs have three checks, and the ten open briefs have no structural checks.

All systems receive the same original English brief and the same 60-s instrumental target. The agent additionally receives the short task instruction described in Section~III; the four baseline systems receive the original brief directly. No system receives a template, reference audio, automatic orchestration, hidden rubric, or quality label.

\subsection{Systems and Baselines}

All systems are evaluated in the environment described in Section~III; model-specific configurations are summarized below.

\paragraph{PMA (ours).}
PMA is instantiated with DeepSeek-V4.1-Flash-1214 \cite{deepseekapi}, an off-the-shelf general-purpose LLM accessed through the official DeepSeek Harness client \cite{deepseekharness}, without music-specific fine-tuning or task-specific training. Generation uses thinking with the default temperature and top-p. PMA has access to these 24 MCP music tools and no audio-feedback tools. Each brief is run in an isolated session and workspace.

\paragraph{ACE-Step 1.5 Base.}
We run the public \nolinkurl{acestep-v15-base} checkpoint with the original English brief, instrumental mode, and a 60-s target, using one fixed seed per brief from a frozen seed table. Full generation settings are provided in the supplementary material.

\paragraph{ACE-Step 1.5 XL + 4B LM.}
We run the \nolinkurl{acestep-v15-xl-sft} checkpoint with the same brief and 60-s target, using the 4B language model with thinking/chain-of-thought enabled. Full settings are provided in the supplementary material.

\paragraph{ACE Music V1.}
We evaluate the released ACE Music V1 model in its default configuration through its official interface. Its outputs span 59.08--60~s across the 20 briefs.

\setcounter{table}{5}
\begin{table*}[t]
\caption{Signal diagnostics: values are medians over the 20 briefs, except Near-clip, which reports the maximum per-track fraction of samples with $|x|\ge 0.999$. The trimmed MIDI-LLM row has model-determined duration and includes intra-clip silence.}
\label{tab:signal}
\centering
\footnotesize
\begin{tabular*}{\textwidth}{@{\extracolsep{\fill}}lccccccc@{}}
\toprule
System & RMS (dBFS) & RMS var.\ (dB) & Stereo corr. & Near-clip & Flatness & $>8$\,kHz share & Silence \\
\midrule
PMA (ours) & $-19.47$ & 3.41 & 0.938 & 0.000 & 0.0008 & 0.0035 & 0.004 \\
ACE-Step 1.5 Base & $-17.01$ & 6.10 & 0.758 & 0.000 & 0.0008 & 0.0013 & 0.038 \\
ACE-Step 1.5 XL + 4B LM & $-16.33$ & 9.43 & 0.725 & 0.000 & 0.0013 & 0.0025 & 0.060 \\
ACE Music V1 & $-17.77$ & 3.52 & 0.814 & 0.000 & 0.0015 & 0.0077 & 0.011 \\
MIDI-LLM (trimmed) & $-21.55$ & 34.73 & 0.868 & 0.000 & 0.0115 & 0.0330 & 0.160 \\
\bottomrule
\end{tabular*}
\end{table*}
\setcounter{table}{2}

\paragraph{MIDI-LLM Llama-3.2-1B.}
We use the public \nolinkurl{slseanwu/MIDI-LLM_Llama-3.2-1B} checkpoint and its official Transformers generation script, with one candidate per brief; full decoding settings are provided in the supplementary material. The model generates symbolic MIDI, which we render with FluidSynth~2.6.3 and the FluidR3\_GM SoundFont (48~kHz, stereo, 32-bit float, reverb and chorus off, unit gain). Because MIDI-LLM does not provide precise duration control, its raw renders vary widely in length. For evaluation, we score each render over its actual length, truncating clips longer than 60~s at 60~s; the resulting clips span 14.48--60~s.

The four baselines span a wide range of generation quality: an open Base checkpoint without a language model, an XL checkpoint with a 4B LM and thinking, a strongly optimized hosted system (ACE Music V1), and a symbolic MIDI-only LLM.

\subsection{Evaluation Metrics}

We designate four core metrics for compact comparison: SongEval Musicality, AudioBox CE, AudioBox PQ, and CLAP 11-window similarity. They cover musicality, listening enjoyment, production quality, and semantic alignment, respectively; the remaining metrics are reported as secondary analyses.

\paragraph{SongEval.}
We use the official SongEval checkpoint \cite{songeval}, loading each WAV at 24~kHz as mono over its full duration. SongEval predicts five dimensions: coherence, musicality, memorability, clarity, and naturalness. Because SongEval is trained on songs with vocals, instrumental audio is out of its training distribution; we therefore interpret its scores as relative indicators rather than absolute ground truth.

\paragraph{AudioBox Aesthetics.}
We use the official \nolinkurl{facebook/audiobox-aesthetics} predictor \cite{audiobox}. Audio is resampled to 16~kHz mono and split into non-overlapping 10-s windows; the final window is zero-padded and predictions are averaged with valid-fraction weighting. The predictor outputs content enjoyment (CE), content usefulness (CU), production complexity (PC), and production quality (PQ). 

\paragraph{CLAP.}
We use the \nolinkurl{laion/larger_clap_music_and_speech} checkpoint \cite{clap}. Each waveform is mixed to mono at 48~kHz and segmented into 10-s windows with a 5-s hop; a 60-s track yields 11 windows, and shorter or longer tracks are zero-padded or truncated at the end. The text is the original brief without a template. We report four variants: (i) the mean cosine similarity between each L2-normalized window embedding and the text embedding; (ii) the cosine similarity between the normalized mean audio embedding and the text embedding; (iii) the rank of the matched prompt among the fixed candidate prompts used by the scorer (lower is better); and (iv) a matched-minus-shuffled control, defined as the similarity to the matched brief minus the mean similarity to ten deterministically selected distractor briefs from the candidate prompt set. CLAP measures semantic alignment, not note-level or structural compliance.

\paragraph{Structural constraint checks.}
All systems face the same audio-only detectors on the ten structured briefs, covering 23 checks in total. The detectors test tempo within 5\%, accepting half-time and double-time equivalents; key via chroma correlation, with relative-major/minor ambiguity explicitly marked as uncertain; timed entrances using energy, low-band, high-band, or percussive features within a tolerance window around the specified time; section contrast; dynamic arcs; filter sweeps; reverb tails; four-on-the-floor patterns; off-beat hi-hat placement; sidechain pumping; and tempo changes. A brief counts as fully passed if all of its checks pass. A conservative pass additionally requires that no check be flagged uncertain. A check can be counted as passed while also being flagged uncertain; uncertain counts are reported separately and are not mutually exclusive with passes. We report passed checks over total checks, the number of fully passed briefs, conservative passes, and the number of uncertain checks. The detector suite was calibrated on 33 synthetic reference cases, matching 32, or 97.0\%, with the remaining relative-major/minor case flagged uncertain. Structural checks are evaluated on the final audio only and are never shown to any system.

\paragraph{Signal diagnostics.}
For each track we compute RMS level, the fraction of samples with $|x|\ge 0.999$ as the near-clipping indicator, left-right correlation, spectral flatness, energy share above 8~kHz, standard deviation of per-second RMS, and silence ratio, defined as the fraction of 50-ms frames below $-50$~dBFS. For the trimmed MIDI-LLM clips, these statistics describe the actual generated span; they should be read descriptively because that row has a different duration protocol, and its RMS variability includes intra-clip silence in the symbolic rendering.

\subsection{Statistical Analysis}

The unit of analysis is the prompt. All five systems complete all 20 briefs, so every comparison uses the full 20 paired prompts. For a metric $f$, system $X$, and baseline $Y$, we compute the prompt-level difference $d_p = f_X(p) - f_Y(p)$ and report its mean, median, and the number of briefs with positive and negative differences. We estimate 95\% confidence intervals with 10{,}000 nonparametric bootstrap resamples of the 20 prompt-level differences. We call a paired difference significant when its 95\% bootstrap interval excludes zero; otherwise we report no significant difference.

\begin{figure*}[t]
\centering
\includegraphics[width=\textwidth]{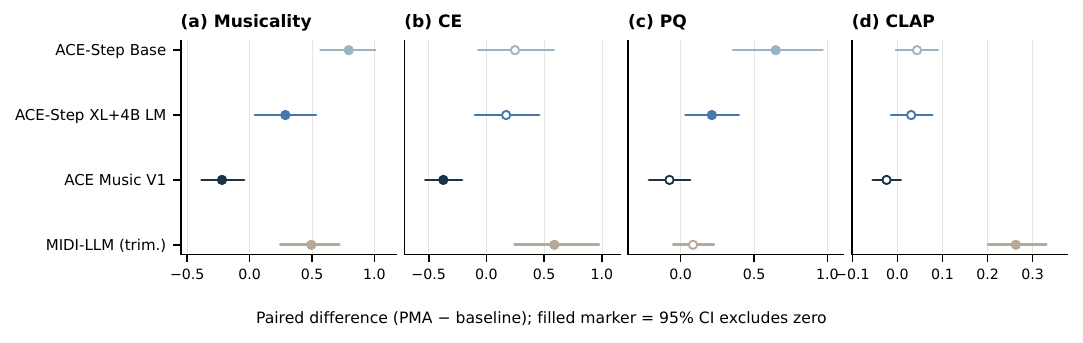}
\caption{Paired differences of PMA relative to each baseline on the four core metrics, with 95\% bootstrap confidence intervals.}
\label{fig:forest}
\end{figure*}

%% file: sections/05_results.tex
\section{Results}

All five systems completed all 20 briefs. We report means over the 20 briefs; paired differences use 95\% percentile bootstrap intervals from 10{,}000 resamples. Complete per-metric tables, including the CLAP mean-embedding, matched--shuffled, and rank variants, and the full paired-difference tables are provided in the supplementary material.

\subsection{Overall Comparison}
Table~\ref{tab:songeval} reports the five SongEval dimensions, and Table~\ref{tab:audiobox_clap} reports AudioBox Aesthetics and CLAP. PMA ranks second among the five systems on each of the four core metrics, behind only ACE Music V1. Relative to ACE-Step 1.5 Base, PMA is significantly higher on all five SongEval dimensions and on AudioBox CU and PQ, with no significant difference on CE and CLAP. Relative to ACE-Step 1.5 XL + 4B LM, PMA is significantly higher on musicality, clarity, naturalness, CU, and PQ; it shows no significant difference on CE, CLAP, coherence, and memorability, and PC is a descriptive measure rather than a quality target. Relative to ACE Music V1, PMA shows no significant difference on PQ, clarity, and CLAP, while scoring lower on musicality, CE, coherence, memorability, naturalness, CU, and PC.

\begin{table}[!htbp]
\caption{SongEval dimension means over the 20 briefs (higher is better). Abbreviations: Coh.\ = coherence; Mus.\ = musicality; Mem.\ = memorability; Clar.\ = clarity; Nat.\ = naturalness. Best value per column in bold.}
\label{tab:songeval}
\centering
\footnotesize
\begin{tabular*}{\columnwidth}{@{\extracolsep{\fill}}lccccc@{}}
\toprule
System & Coh. & Mus. & Mem. & Clar. & Nat. \\
\midrule
PMA & 3.161 & 2.997 & 2.901 & 2.947 & 2.877 \\
ACE-Step 1.5 Base & 2.368 & 2.203 & 2.143 & 2.057 & 2.104 \\
ACE-Step 1.5 XL+4B LM & 2.913 & 2.711 & 2.697 & 2.526 & 2.584 \\
ACE Music V1 & \textbf{3.449} & \textbf{3.219} & \textbf{3.160} & \textbf{3.109} & \textbf{3.058} \\
MIDI-LLM (trimmed) & 2.639 & 2.503 & 2.443 & 2.342 & 2.374 \\
\bottomrule
\end{tabular*}
\end{table}
\subsection{Dimension-Level Analysis}
Across SongEval dimensions, PMA's clearest advantage over ACE-Step 1.5 XL + 4B LM is in clarity, followed by naturalness, musicality, coherence, and memorability. This pattern is consistent with explicit control over voices, instruments, and mix settings; we do not attribute it causally without ablation.

AudioBox Aesthetics shows a more nuanced pattern. PMA is significantly higher than both ACE-Step 1.5 variants on CU and PQ, while CE shows no significant difference from either variant. Relative to ACE Music V1, PMA shows no significant difference on PQ but is lower on CU; PC is lower than all three ACE systems and remains a descriptive measure rather than a quality target.

For CLAP, PMA shows no significant difference from ACE-Step 1.5 Base, ACE-Step 1.5 XL + 4B LM, or ACE Music V1, while it is significantly higher than trimmed MIDI-LLM; its prompt ranking is the best among the five systems. These results indicate competitive semantic alignment with the input briefs.

\subsection{Paired Differences}
Fig.~\ref{fig:forest} visualizes the prompt-level paired differences on the four core metrics against each baseline, and full numerical tables are provided in the supplementary material. The pattern matches Table~\ref{tab:songeval} and Table~\ref{tab:audiobox_clap}: PMA is significantly higher than ACE-Step 1.5 Base on all five SongEval dimensions and on CU and PQ; significantly higher than ACE-Step 1.5 XL + 4B LM on musicality, clarity, naturalness, CU, and PQ, with no significant difference on CE and CLAP; and lower than ACE Music V1 on musicality, CE, coherence, memorability, naturalness, CU, and PC, with no significant difference on PQ, clarity, and CLAP. Against trimmed MIDI-LLM, PMA is significantly higher on all five SongEval dimensions, CE, CLAP, and ranking, while CU, PC, and PQ show no significant difference; these comparisons follow the trimmed MIDI-LLM protocol described in Section~IV.

\begin{table}[H]
\caption{AudioBox Aesthetics and CLAP results over the 20 briefs. Higher is better except for CLAP rank (lower is better); PC is descriptive and higher is not necessarily better. Best quality value per column in bold.}
\label{tab:audiobox_clap}
\centering
\scriptsize
\begin{tabular*}{\columnwidth}{@{\extracolsep{\fill}}lcccccc@{}}
\toprule
System & CE & CU & PC & PQ & CLAP & Rank$\downarrow$ \\
\midrule
PMA & 6.987 & 7.872 & 5.077 & 8.003 & 0.483 & \textbf{11.85} \\
ACE-Step 1.5 Base & 6.739 & 7.445 & 5.348 & 7.355 & 0.440 & 13.80 \\
ACE-Step 1.5 XL+4B LM & 6.816 & 7.670 & 5.234 & 7.790 & 0.453 & 15.35 \\
ACE Music V1 & \textbf{7.360} & \textbf{8.013} & 5.334 & \textbf{8.079} & \textbf{0.507} & 12.75 \\
MIDI-LLM (trimmed) & 6.398 & 7.808 & 4.637 & 7.919 & 0.220 & 42.50 \\
\bottomrule
\end{tabular*}
\end{table}
\subsection{Structural Constraint Following}
Table~\ref{tab:structure} reports the structural-check outcomes on the ten structured briefs, covering 23 checks in total. PMA achieves the highest overall pass rate among the five systems and fully passes three of the ten briefs, matching ACE Music V1. ACE-Step 1.5 Base and XL + 4B LM pass fewer checks, and trimmed MIDI-LLM passes the fewest with no fully passed brief. Because these checks rely on audio-only heuristic detectors, we treat structural control as supporting evidence rather than a standalone quality claim.

\begin{table}[H]
\caption{Structural constraint checks on the ten structured briefs (23 checks in total). Full: all checks for a brief pass. Cons.: conservative pass (no uncertain flags). Unc.: number of checks flagged uncertain; uncertain flags may overlap with passed checks. Best value per column in bold where higher is better.}
\label{tab:structure}
\centering
\footnotesize
\begin{tabular*}{\columnwidth}{@{\extracolsep{\fill}}lccccc@{}}
\toprule
System & Pass/Tot. & Rate & Full & Cons. & Unc. \\
\midrule
PMA & \textbf{14/23} & \textbf{60.9\%} & \textbf{3/10} & \textbf{2/10} & 8 \\
ACE-Step 1.5 Base & 10/23 & 43.5\% & 1/10 & 0/10 & 12 \\
ACE-Step 1.5 XL+4B LM & 10/23 & 43.5\% & 2/10 & 1/10 & 12 \\
ACE Music V1 & 12/23 & 52.2\% & \textbf{3/10} & \textbf{2/10} & 13 \\
MIDI-LLM (trimmed) & 5/23 & 21.7\% & 0/10 & 0/10 & 15 \\
\bottomrule
\end{tabular*}
\end{table}
\subsection{Open Versus Structured Briefs}
The pattern differs between brief types. On the ten open briefs, PMA outperforms ACE-Step 1.5 XL + 4B LM on all four reported metrics and approaches ACE Music V1 on PQ and CE, while trailing on musicality and CLAP. On the ten structured briefs, PMA remains close to ACE-Step 1.5 XL + 4B LM on musicality and PQ and leads on CLAP, while ACE Music V1 retains an edge on both subsets.

With only ten briefs per group, these subgroup comparisons are descriptive. Trimmed MIDI-LLM lags substantially behind the other systems on both open and structured briefs.

\subsection{Signal Diagnostics}
Table~\ref{tab:signal} reports median signal diagnostics. PMA produces no near-clipping, and its dynamic variability is close to ACE Music V1 and markedly lower than both ACE-Step 1.5 variants. Its left-right correlation is higher than all baselines, indicating a narrower stereo image, and its spectral flatness is among the lowest of the five systems, reflecting a more tonal spectrum. Its silence ratio is near zero, indicating that the full 60-s duration is actively filled.

Trimmed MIDI-LLM shows much higher RMS variability and silence ratio, largely reflecting its model-determined duration and intra-clip silence; its diagnostics are not directly comparable to the 60-s systems. These diagnostics are descriptive rather than quality labels, but they consistently suggest that arrangement layering, stereo width, timbral variation, and performance dynamics are the main remaining improvement directions for programmatic systems.

%% file: sections/06_conclusion.tex
\section{Conclusion}

Can a general-purpose LLM agent, without music-specific fine-tuning or any rendered-audio feedback, produce a competitive 60-second instrumental track and an editable project? Our results suggest yes, with clear boundaries. Using a general-purpose LLM, 24 music-production tools, an editable symbolic project, and a deterministic renderer, we compared PMA with ACE-Step 1.5 Base, ACE-Step 1.5 XL + 4B LM, ACE Music V1, and MIDI-LLM on 20 identical briefs. PMA ranked second among the five systems on all four core metrics. It was significantly higher than ACE-Step 1.5 Base on all five SongEval dimensions and on CU and PQ, and significantly higher than ACE-Step 1.5 XL + 4B LM on musicality, clarity, naturalness, CU, and PQ. PMA showed no significant difference from ACE Music V1 on PQ, clarity, and CLAP, while scoring lower on musicality, CE, coherence, memorability, naturalness, CU, and PC. It also achieved the highest structural-check pass rate. Its remaining quality gaps were musicality, listening enjoyment, stereo width, and timbre.

The explicit symbolic workflow is model-agnostic and keeps every production decision inspectable and editable, which may make it suitable for broader tasks such as reference-conditioned or iterative composition. Evaluating these extensions and the effect of stronger base models is left to future work.

Taken together, our results are consistent with our working hypothesis: the distance between a general-purpose LLM agent and a good piece of music is often less about missing musical knowledge than about whether it is given a suitable set of tools. This work is an early step toward music-production agents that are both competitive with end-to-end generators and inspectable, controllable, and adaptable.

\subsection{Future Work}

Several directions follow. First, stronger agent evaluations should test a wider range of base LLMs and model scales, different reasoning budgets, and multi-agent divisions of labor (e.g., producer, arranger, and mixing agents). Ablations that isolate the contribution of planning, tool use, and musical priors would clarify how much of the current performance comes from the base model versus the workstation.

Second, richer and more complex requests should be studied. These include reference-conditioned generation from a short audio clip, a style or genre reference, a melody, a harmony, or an existing mix; lyrics, vocals, and songwriting; longer and multi-section forms; dense local constraints at specific timestamps; and iterative, region-level revision in which a user or the agent asks to modify only one part of an existing project.

Third, richer tools and sound sources are a direct path to closing the remaining quality gap. Promising directions include higher-quality synthesis, samplers and neural instruments, more expressive performance controls, deeper mixing and mastering tools, audio analysis and audio-grounded feedback, and retrieval from sample or style libraries. A particularly natural extension is a hybrid workflow in which an end-to-end text-to-music model is itself exposed as a callable tool: the agent can combine explicit symbolic control and inspection with the timbre and musicality of neural audio generators.

Fourth, more trustworthy evaluation is needed. This includes large-scale blind human listening studies, a larger and more diverse benchmark across styles, lengths, languages, and vocal/instrumental settings, reporting variance across multiple seeds and samples, and metrics for editing flexibility, cost, and latency. It also calls for creativity and diversity measures---such as variation in instrumentation, harmony, rhythm, and structure across samples---so that the expressive flexibility of tool-augmented agents can be assessed rather than asserted. Safety, attribution, licensing, and provenance for sound sources and style imitation are further considerations as the paradigm matures. Beyond instrumental generation, human-in-the-loop studio workflows and cross-task generalization to songs, sound design, game audio, and adaptive music are promising next targets.